\documentclass[aps,  onecolumn, 10pt, amssymb, amsmath, amsfonts, nofootinbib, showkeys]{revtex4-2}
\setcitestyle{numbers,square}
\usepackage{lineno}
\usepackage{amsmath,amssymb,amsthm}
\usepackage{mathrsfs}
\usepackage{amsfonts}
\usepackage[T2A]{fontenc}
\usepackage{graphicx}
\usepackage{hhline}
\usepackage{array}
\usepackage{lipsum}
\usepackage{subcaption, gensymb}
\usepackage{rotating}
\usepackage{multirow}
\usepackage{url}
\usepackage{tensor}
\usepackage{xcolor}
\usepackage{diagbox}
\usepackage{booktabs}
\usepackage{caption} 
\usepackage{colortbl}

\def\fracs#1#2{{}^{#1}\hspace{-0.25em}/%
	\hspace{-0.15em}_{#2}^{\vphantom{1}}}

\makeatletter
\gdef\th@remark{%
	\thm@headfont{\small\scshape}%
}
\makeatother
\theoremstyle{remark}
\newtheorem{rem}{Remark}

\makeatletter
\g@addto@macro\@mkpream@relax{\let\@endpbox\relax}
\makeatother
\begin{document}

\title{Dynamics of Two Spinning Bodies through 1.5 Post-Newtonian Order: Reduction and Spherical Orbits.}
\author{Ivan Bizyaev}
\affiliation{Institute of Mathematics and Mechanics of the Ural Branch of RAS,
ul. S.Kovalevskoi 16, 620990 Ekaterinburg, Russia}
\email{ bizyaevtheory@gmail.com}
\begin{abstract}
We consider the two-body problem in the 1.5 post-Newtonian (1.5PN) approximation. The corresponding Hamiltonian system has five degrees of freedom and is completely integrable by virtue of the Liouville–Arnold theorem.
We propose a new two-step method for separating variables. First, we choose variables that allow us to isolate a closed subsystem with two degrees of freedom. Second, we show that the study of this reduced system can be reduced to the analysis of two independent Hamiltonian systems, each with one degree of freedom.
We perform a qualitative analysis of these systems. In particular, we obtain new results on the stability of spherical orbits. We also discuss the prospects for applying the newly introduced variables at higher post-Newtonian orders.
\end{abstract}

			\maketitle
			\tableofcontents

\section{Introduction}

The detection of gravitational waves from black hole mergers by the LIGO, Virgo, and KAGRA detectors \cite{Abac} has given new impetus to research on the two-body problem in general relativity theory. Next-generation detectors, such as LISA \cite{AmaroSeoane} and the Einstein Telescope \cite{Maggiore}, will enable more detailed studies of the dynamics of binary systems. Accurate modeling of gravitational-wave signals from such systems requires further advances in methods for solving the two-body problem \cite{AfshordiLISA}.
One approach to modeling the motion of colliding black holes is provided by numerical relativity, which relies on the numerical solution of a system of nonlinear partial differential equations. Another approach (see \cite{Schafer2024} for details) is based on the inclusion of post-Newtonian (PN) corrections to the two-body problem in Newtonian gravity. The inclusion of these corrections yields good agreement with the results of numerical relativity (see, e.g., \cite{Hannam2008, Campanelli2009}), although the accuracy of the approximation decreases as the bodies approach each other.

The advantage of restricting the post-Newtonian corrections to orders below 4PN (i.e., by discarding terms of order $1/c^8$ and higher) is that the problem reduces to a finite-dimensional dynamical system, which facilitates numerical integration and allows the application of methods of qualitative analysis.
This study examines the application of these methods to the two-body problem in the 1.5PN approximation.

Throughout this paper, we adopt ADM (Arnowitt--Deser--Misner) coordinates. Upon transformation
to the center-of-mass frame, the problem in the post-Newtonian approximation is then described
by a Hamiltonian system with five degrees of freedom \cite{Damour2000, Damour2008}. In the
1.5PN approximation, this system is completely integrable by the Liouville--Arnold theorem
\cite{ArnoldKozlov}, since it admits five independent first integrals
\cite{Buonanno2006} in pairwise involution. The 1.5PN approximation incorporates the spin--orbit interaction,
which, for arbitrary spin orientations, gives rise to trajectories that do not lie in a fixed
plane \cite{Barker}.

A closely related problem was considered in \cite{GrossmanLevin1, GrossmanLevin2}, differing
from the present one in that the orbital Hamiltonian includes terms through 3PN order
(see Section~\ref{diss} for details).
In those studies, separation of variables was achieved only in cases where the orbital angular
momentum and the spin of both bodies are directed along the same straight line.
In what follows, such configurations will be referred to as {\it collinear configurations}.

In \cite{TanayStein2021, TanayStein2023}, action--angle variables were introduced for the
1.5PN approximation, allowing the system to be reduced to quadratures. Explicit, albeit rather
cumbersome, expressions for the action variables were derived, and a method for constructing
the conjugate angle variables was proposed. Meanwhile, considerable insight into the dynamics
of the system can be gained even without introducing action--angle variables,
by relying solely on separation of variables\footnote{By separation of variables \cite{Perelomov, tsiganov2004toda}, we mean
the reduction of a system with many degrees of freedom to the integration of a sequence of
one-dimensional problems.} \cite{BolsinovBorisovMamaev}.

In a recent preprint \cite{Witzany2026}, separation of variables was achieved in the Hamilton--Jacobi equation at 1.5PN and higher orders.
A distinctive feature of this approach is that the canonical coordinates employed become degenerate for collinear configurations. It was noted that the resulting coordinate singularities are removable.

In this study, we perform separation of variables in the equations of motion at 1.5PN order
using a different set of coordinates.
In these coordinates, the Poisson bracket becomes noncanonical, but the equations of motion
remain free of singularities.
Moreover, the equations of motion take an algebraic form and contain no trigonometric functions, which simplifies the search for particular periodic solutions and fixed points as well as the analysis of their stability.

Separation of variables is performed in two stages (see Section~\ref{SectionReduction}).
First, a reduction is carried out using the redundant variables $\boldsymbol{Z}$ and $\Delta$
together with the variables $r$ and $p_r$.
This reduction yields a system with two degrees of freedom.
In \cite{TanayStein2021, TanayStein2023, ChoLee2019}, quantities equivalent to the redundant
variables $\boldsymbol{Z}$ and $\Delta$ up to constant factors were employed to construct action--angle variables.
However, it was not observed that these functions form a closed nonlinear Poisson bracket.
Interestingly, a Poisson bracket of this type has previously arisen in studies of the dynamics
of three point vortices on the sphere ${\bf S}^2$ \cite{BorisovPavlov} and of the averaged
Newtonian two-rigid-body problem
\cite{TurnerCrespo}.
Second, we show that the analysis of the reduced system can be further reduced to that of two independent Hamiltonian systems, each with one degree of freedom.

In Section~\ref{sectionOrbit}, we carry out a qualitative analysis of these Hamiltonian systems with one degree of freedom. We show that the results concerning the stability of spherical orbits obtained in \cite{GrossmanLevin1, GrossmanLevin2} are incomplete. Finally, in the concluding section, we discuss possible avenues
for using the variables introduced here for higher-order PN approximations.

The separation of variables obtained and the critical solutions identified in this study make
it possible to locate resonant tori in phase space by analogy with \cite{BizyaevMamaevD},
where this was done for geodesics of the Kerr metric. This will be the subject of future
research.

Throughout this paper, we use the following notation. Superscripts indicate quantities
of each of the two bodies: the superscript $a$ refers to the first body
and the superscript $b$, to the second.
We denote the angular momentum and the mass of the first body by $\boldsymbol{S}^a$ and $m^a$,
and the corresponding quantities of the second body by $\boldsymbol{S}^b$ and $m^b$, respectively.
Vectors are denoted by bold italic letters  $\boldsymbol{x}, \boldsymbol{y}, \dots$, and their scalar and vector products are written as 
 $(\boldsymbol{x}, \boldsymbol{y})$ and $\boldsymbol{x} \times \boldsymbol{y}$, respectively.
Matrices are denoted by bold upright letters.
Furthermore, $c$ denotes the speed of light and $G$ denotes the gravitational constant.

\section{Equations of Motion}
\begin{figure}[!ht]
    \begin{center}
        \includegraphics[scale=1.1]{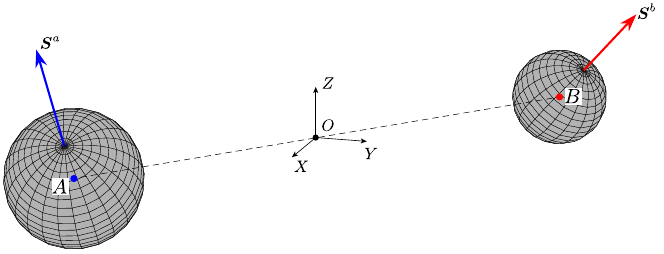}
    \end{center}
    \caption{Two bodies with angular momenta}
    \label{figTwoBody}
\end{figure}

Consider the relative motion of a two-body system in the center-of-mass reference frame $OXYZ$,
defined by the condition $\boldsymbol{p}^a + \boldsymbol{p}^b = 0$ (see Fig.~\ref{figTwoBody}). Let $\boldsymbol{p}=\boldsymbol{p}^a=-\boldsymbol{p}^b$ denote the momentum and $\boldsymbol{r}=\boldsymbol{r}^a - \boldsymbol{r}^b$ the relative position vector.
Assume that ADM coordinates are used \cite{Schafer2024}.

The two-body Hamiltonian at the 1.5PN order can be written in the following form \cite{Damour2000, Damour2008}:
\begin{align}
    \label{eqH}
    H(\boldsymbol{r}, \boldsymbol{p}, \boldsymbol{S}^{a}, \boldsymbol{S}^{b}) &=H_\text{Newt} + H_{1PN} + H_{SO}, \quad H_\text{Newt} = \frac{\boldsymbol{p}^2}{2} - \frac{1}{r}, \nonumber\\
    H_{1PN} &= \frac{3\eta - 1}{8}\boldsymbol{p}^4 - \frac{3 + \eta}{2r}\boldsymbol{p}^2 - \frac{\eta}{2r^3}(\boldsymbol{p}, \boldsymbol{r})^2 + \frac{1}{2r^2},\\
    H_{SO} &= \frac{\eta (4+ 3\zeta)}{2r^3}(\boldsymbol{S}^a, \boldsymbol{r}\times \boldsymbol{p}) + \frac{\eta(4\zeta + 3)}{2 \zeta r^3}(\boldsymbol{S}^b, \boldsymbol{r}\times \boldsymbol{p}),\nonumber
\end{align}
where $r=\sqrt{\boldsymbol{r}^2}$.
The parameters appearing in the Hamiltonian \eqref{eqH} depend on the masses of the two bodies as follows:
\begin{equation}
\label{eqZetta}
\zeta = \frac{m^b}{m^a}\in(0,1], \quad \eta = \frac{m^a m^b}{(m^a + m^b)^2}=\frac{\zeta}{(1 + \zeta)^2} \in(0, \fracs{1}{4} ],
\end{equation}
where it is assumed that $m^a\geqslant m^b$.
The equations of motion take the following form:
\begin{equation}
\label{eqSystems}
\begin{gathered}
\frac{d\boldsymbol{r}}{dt}=\frac{\partial H}{\partial \boldsymbol{p}}, \quad \frac{d\boldsymbol{p}}{dt}=-\frac{\partial H}{\partial \boldsymbol{r}}, \\
\frac{d\boldsymbol{S}^a}{dt}=\frac{\partial H}{\partial \boldsymbol{\boldsymbol{S}^a}} \times \boldsymbol{S}^a, \quad
\frac{d\boldsymbol{S}^b}{dt}=\frac{\partial H}{\partial \boldsymbol{\boldsymbol{S}^b}} \times \boldsymbol{S}^b.
\end{gathered}
\end{equation}

In the preceding discussion, we have used dimensionless variables. The transformation to dimensional quantities is given by
\cite{Nagar2011, Damour2008B}:
\begin{equation}
\label{bvar}
\begin{gathered}
\widehat{\boldsymbol{p}}=\boldsymbol{p}\mu c, \quad \widehat{\boldsymbol{r}}=\boldsymbol{r} \frac{G m }{c^2}, \quad \widehat{t}=t \frac{G m}{c^3}, \quad
\widehat{\boldsymbol{S}}^a=\boldsymbol{S}^a\frac{Gm\mu}{c}, \quad \widehat{\boldsymbol{S}}^b=\boldsymbol{S}^b\frac{Gm\mu}{c}, \\
\mu = \frac{m^a m^b}{m^a + m^b}, \quad m =m^a + m^b,
\end{gathered}
\end{equation}
where $\widehat{x}$ denotes the dimensional counterpart of the variable $x$.

The application of the post-Newtonian approximation requires smallness of the two quantities
$$
\frac{\sqrt{\widehat{\boldsymbol{v}}^2}}{c},\quad \frac{\sqrt{Gm}}{c\sqrt{\widehat{r}}},
$$
which correspond to the conditions of small translational velocities and
a weak gravitational field, respectively.
For trajectories of the system \eqref{eqSystems} along which $r$ decreases or $\sqrt{\boldsymbol{p}^2}$
approaches unity, the accuracy of the post-Newtonian expansion employed here deteriorates
substantially, and higher-order corrections must be taken into account.

We assume that both bodies are black holes. Consequently, the magnitude of the angular momentum
of each body satisfies the following bounds \cite{GrossmanLevin2}:
\begin{equation}
\label{eqSSab}
\sqrt{(\boldsymbol{S}^a, \boldsymbol{S}^a)} \in (0, \zeta^{-1}), \quad
\sqrt{(\boldsymbol{S}^b, \boldsymbol{S}^b)} \in (0, \zeta).
\end{equation}

\section{First Integrals}
The system \eqref{eqSystems} has dimension $n=12$ and governs the evolution of the vector $\boldsymbol{z}=(\boldsymbol{S}^a, \boldsymbol{S}^b, \boldsymbol{p}, \boldsymbol{r})$.
The Poisson brackets between the components of this vector are given by
\begin{equation}
\label{eqSSS}
\{ S^a_i, S^a_j \} = \varepsilon_{ijk} S^a_k, \ \{ S^b_i, S^b_j \} = \varepsilon_{ijk} S^b_k, \ \{ r_i, p_j \}=\delta_{ij},
\end{equation}
where only the nonzero Poisson brackets are listed, $\varepsilon_{ijk}$ is the Levi-Civita symbol, and $\delta_{ij}$ is the Kronecker symbol.

The equations of motion \eqref{eqSystems} can be written in Hamiltonian form in the standard way \cite{ArnoldKozlov}
\begin{equation}
\label{eqHa}
\frac{dz_i}{dt} = \{z_i, H \}, \quad i=1,\dots,n.
\end{equation}
In practice, for the explicit evaluation of Poisson brackets, it is more convenient (see, e.g., \cite{NovikovTaimanovBook}) to introduce the Poisson tensor ${\bf J}=\| \{ z_i, z_j \} \|$.
In this case, the Poisson bracket between arbitrary functions $f(\boldsymbol{z})$ and $g(\boldsymbol{z})$ is given by
$$
\{ f,g \} = J^{ij}\frac{\partial f}{\partial z_i}\frac{\partial g}{\partial z_j},
$$
and the Hamiltonian form analogous to \eqref{eqHa} reads
$$
\frac{d\boldsymbol{z}}{dt} = {\bf J} \frac{\partial H}{\partial \boldsymbol{z}}.
$$

The matrix ${\bf J}$ is degenerate, since ${\rm rank}{\bf J}=10$. It therefore admits two independent Casimir functions, which are also first integrals of the system \eqref{eqSystems}:
$$
(\boldsymbol{S}^a, \boldsymbol{S}^a), \quad (\boldsymbol{S}^b, \boldsymbol{S}^b).
$$
Consequently, the Hamiltonian system \eqref{eqSystems} has five degrees of freedom.

In addition to the Casimir functions, the system \eqref{eqSystems} admits the first integrals
\begin{equation}
\label{eqFa}
\boldsymbol{L}^2 = {\rm const}, \quad \boldsymbol{M} = \boldsymbol{L} + \boldsymbol{S}^a + \boldsymbol{S}^b={\rm const},
\end{equation}
where $\boldsymbol{L}=\boldsymbol{r}\times\boldsymbol{p}$ is the orbital angular momentum of the system. The vector $\boldsymbol{M}=(M_1, M_2,M_3)$ represents the total angular momentum of the system. Its components form the Lie algebra $so(3)$:
$$
\{ M_1, M_2 \} = M_3, \quad \{ M_1, M_2 \}=-M_2, \quad \{ M_2, M_3 \}=M_1.
$$
As can be seen, the first integrals \eqref{eqFa} are not in involution, but $\boldsymbol{M}^2$
and one of the components  of the total angular momentum, for example, $M_3$, are always in
involution.

Furthermore, the system \eqref{eqSystems} admits an additional first integral \cite{Buonanno2006}
$$
F=(4+ 3\zeta)(\boldsymbol{S}^a,\boldsymbol{L}) + \frac{4\zeta + 3}{\zeta}(\boldsymbol{S}^b, \boldsymbol{L}).
$$
Thus, the system under consideration, which has five degrees of freedom, admits five first integrals in involution, namely, $H$, $\boldsymbol{L}^2$, $\boldsymbol{M}^2$, $M_3$, and $\boldsymbol{F}$.
Consequently, by the Liouville--Arnold theorem \cite{ArnoldKozlov}, the system \eqref{eqSystems} with the Hamiltonian \eqref{eqH} is completely integrable by quadratures.

\section{Reduction and Reconstruction}
\label{SectionReduction}
To reduce the problem under consideration to quadratures, we perform a reduction.
We introduce new variables
\begin{equation}
\label{eqZ123Delta}
\begin{gathered}
Z_1=\frac{(\boldsymbol{S}^a, \boldsymbol{S}^b)}{c_a c_b}, \quad Z_2=\frac{(\boldsymbol{S}^a, \boldsymbol{L})}{\ell c_a }, \quad
Z_3=\frac{(\boldsymbol{S}^b, \boldsymbol{L})}{\ell c^b}, \\
\Delta=\frac{(\boldsymbol{L}, \boldsymbol{S}^a \times \boldsymbol{S}^b)}{\ell c_a c_b}, \quad r=\sqrt{\boldsymbol{r}^2}, \quad
p_r=\frac{(\boldsymbol{r}, \boldsymbol{p})}{\sqrt{\boldsymbol{r}^2}},
\end{gathered}
\end{equation}
where $c_a=\sqrt{(\boldsymbol{S}^a, \boldsymbol{S}^a)}$, $c_b=\sqrt{(\boldsymbol{S}^b, \boldsymbol{S}^b)}$, and $\ell=\sqrt{\boldsymbol{L}^2}$ denote the values of the corresponding first integrals. According to \eqref{eqSSab}, we have
$$
c_a\in(0, \zeta^{-1}), \quad c_b\in(0, \zeta).
$$

The components of the vector $\boldsymbol{Z}=(Z_1, Z_2, Z_3)$ and the variable $\Delta$ satisfy the relation
\begin{equation}
\label{eqC}
D(\boldsymbol{Z}, \Delta)=\Delta^2 + Z_1^2 + Z_2^2 + Z_3^2 - 2 Z_1 Z_2 Z_3 - 1=0,
\end{equation}
which follows from the expression for the surface area of the parallelepiped spanned by the vectors $\boldsymbol{S}^a$, $\boldsymbol{S}^b$, and $\boldsymbol{L}$. Furthermore, each component of the vector $\boldsymbol{Z}$ lies in the interval $[-1,1]$.

Let $\boldsymbol{y}=(\boldsymbol{Z}, \Delta, r, p_r)$ denote the set of new variables. The key property of these variables is that they serve as reduced variables because they are in involution with three first integrals:
$$
\{ y_i, \boldsymbol{L}^2 \}=0, \quad \{ y_i, \boldsymbol{M}^2 \}=0, \quad \{ y_i, M_3\}=0, \quad i=1,\dots,6.
$$
The nonzero Poisson brackets among the components of $\boldsymbol{y}$ are
\begin{subequations}
\label{eqG0}
\begin{align}
\{ Z_1, Z_2 \} = \frac{\Delta}{c_a}, \quad
\{ Z_1, Z_3 \} = -\frac{\Delta}{c_b}, &\quad
\{ Z_2, Z_3\}=\frac{\Delta}{\ell},  \nonumber\\
  \{ Z_1, \Delta\} = \frac{Z_1Z_3 - Z_2}{c_a}
- \frac{Z_1Z_2 - Z_3}{c_b},   \
\{ Z_2, \Delta\} &= \frac{Z_1Z_2 - Z_3}{\ell} -\frac{Z_2Z_3 - Z_1}{c_a}, \quad
\label{eqG0A}\\
 \{ Z_3, \Delta\} = \frac{Z_2Z_3 - Z_1}{c_b}&
- \frac{Z_1Z_3 - Z_2}{\ell},   \nonumber\\
 \quad \quad \{r,p_r\} =1. \label{eqG0B}
\end{align}
\end{subequations}

We denote the Poisson tensor in the reduced variables by $\widetilde{{\bf J}}=\| \{ y_i, y_j \} \|$.
Since ${\rm rank} \widetilde{\bf J}=4$, this tensor admits two Casimir functions. One is the function $D$ in \eqref{eqC}, and the other is given by
\begin{equation}
\label{eqC2}
\begin{gathered}
N(\boldsymbol{Z})=\frac{Z_1}{\ell} + \frac{Z_2}{c_b} + \frac{Z_3}{c_a}=\frac{\boldsymbol{M}^2 - \ell^2 - c_a^2 - c_b^2}{2\ell c_a c_b } .
\end{gathered}
\end{equation}

As can be seen from \eqref{eqG0A}, the Poisson brackets among the components of $\boldsymbol{Z}$ and the variable $\Delta$ generate a quadratic subalgebra. This algebra has previously arisen in the analysis
of the dynamics of three point vortices on the sphere ${\bf S}^2$ \cite{BorisovPavlov} and
in the treatments of the averaged Newtonian two-rigid-body problem \cite{Laskar, TurnerCrespo}.

\begin{rem}
For the Poisson bracket \eqref{eqG0A}, we choose $Z_1$ as the generalized momentum and determine the conjugate coordinate $q(\boldsymbol{Z}, \Delta)$ from the condition
\begin{equation}
\label{eqKan}
\{Z_1,q\}=1.
\end{equation}
One solution of this equation is given by
$$
\begin{gathered}
q=\frac{1}{\Theta_q}\arctan\frac{\Delta\sqrt{Q_q}}{Y_q}, \\
Q_q=\left(\frac{1}{c_a}-\frac{1}{c_b}\right)^2
+\frac{2(1+Z_1)}{c_ac_b}>0, \qquad
Y_q=\frac{Z_1Z_3-Z_2}{c_a}-\frac{Z_1Z_2-Z_3}{c_b}.
\end{gathered}
$$
Since $D$ and $N$ are Casimir functions (i.e., they are in involution with any function of $\boldsymbol{Z}$ and $\Delta$), the only independent nonzero bracket among the variables $(q, Z_1, D, N)$ is given by \eqref{eqKan}. Thus, the Poisson bracket \eqref{eqG0} is reduced to canonical form. However, the variable $q$ will not be used in what follows.
\end{rem}

\begin{figure}[!ht]
		\begin{center}
			\includegraphics[scale=0.7]{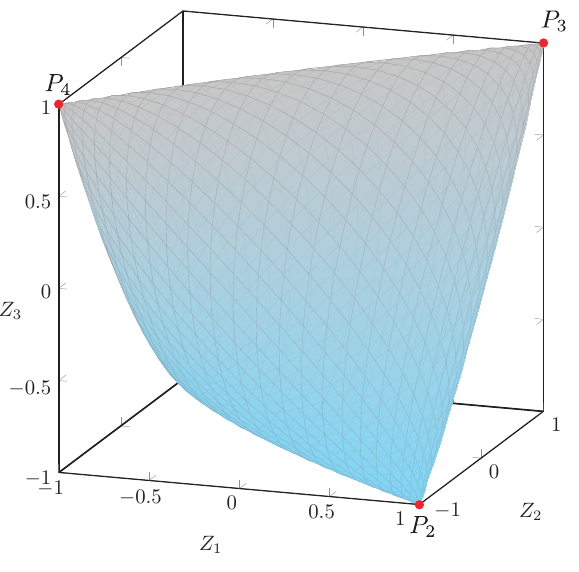}
		\end{center}
		\caption{Surface defined by the relation $D(\boldsymbol{Z}, 0)=0$. The points at which the three vectors $\boldsymbol{L}$, $\boldsymbol{S}^a$, and $\boldsymbol{S}^b$ are parallel are marked in red.}
		\label{figTet}
	\end{figure}

The topology of the symplectic leaf of the subalgebra \eqref{eqG0A}, determined by the Casimir functions $D(\boldsymbol{Z}, \Delta)=1$ and $N(\boldsymbol{Z})$, is examined in detail in \cite{BorisovMamaevBizyaev}. There are five distinguished points at which the Poisson brackets \eqref{eqG0A} vanish identically. Consequently, at each of these points, ${\rm rank}\widetilde{ {\bf J}}=2$ and $\Delta=0$. We denote these points by $P_1,\ldots,P_5$ and list the corresponding values of the vector $\boldsymbol{Z}$ (see Fig.~\ref{figTet}):
\begin{itemize}
\item[$P_1$:]  $\boldsymbol{Z}=(1,1,1)$, then
$\boldsymbol{L}\uparrow\uparrow\boldsymbol{S}^a$,
$\boldsymbol{S}^a\uparrow\uparrow\boldsymbol{S}^b$;
\item[$P_2$:]  $\boldsymbol{Z}=(1,-1,-1)$, then
$\boldsymbol{L}\uparrow\downarrow\boldsymbol{S}^a$,
$\boldsymbol{S}^a\uparrow\uparrow\boldsymbol{S}^b$;
\item[$P_3$:]  $\boldsymbol{Z}=(-1,1,-1)$, then
$\boldsymbol{L}\uparrow\uparrow\boldsymbol{S}^a$,
$\boldsymbol{S}^a\uparrow\downarrow\boldsymbol{S}^b$;
\item[$P_4$:]  $\boldsymbol{Z}=(-1,-1,1)$, then
$\boldsymbol{L}\uparrow\downarrow\boldsymbol{S}^a$,
$\boldsymbol{S}^a\uparrow\downarrow\boldsymbol{S}^b$;
\item[$P_5$:]   $Z_1=\dfrac{\ell^2-c_a^2-c_b^2}{2c_ac_b}$,
$Z_2=\dfrac{c_b^2-\ell^2-c_a^2}{2\ell c_a}$,
$Z_3=\dfrac{c_a^2-\ell^2-c_b^2}{2\ell c_b}$;
in this case, the total angular momentum of the system vanishes:
$\boldsymbol{M}=0$.
\end{itemize}
Except at these five points, the symplectic leaf of the subalgebra \eqref{eqG0A} is diffeomorphic to the two-dimensional sphere \cite{BorisovMamaevBizyaev}. At each of these points, the leaf is zero-dimensional, and hence these points define an invariant manifold of the original system \eqref{eqSystems}. In what follows, we refer to the two-body configurations corresponding to the points $P_1, \dots,P_4$ as {\it collinear configurations}, since all three vectors $\boldsymbol{S}^a$, $\boldsymbol{S}^b$, and $\boldsymbol{L}$ are parallel in these configurations.

\begin{rem}
For the subalgebra \eqref{eqG0A}, the transformation to the variables used in point vortex dynamics \cite{BorisovPavlov} is given by
$$
\boldsymbol{M}_\text{vort} = 2(1 - \boldsymbol{Z}), \quad \Delta_\text{vort}=\Delta.
$$
The parameters $\ell$, $c_a$, and $c_b$ correspond to the negatives of the respective vortex strengths. Note that, in the point vortex problem, the collinear configurations correspond to the coalescence of two or three vortices.
\end{rem}

In the reduced variables, the Hamiltonian \eqref{eqH} takes the form
\begin{equation}
\label{eqHred}
\begin{aligned}
H=&\frac{3\eta-1}{8r^4}( r^2p_r^2+\ell^2)^2 +\frac{p_r^2}{2} -\frac{p_r^2}{r}\left(\eta+\frac32\right)
+ \frac{\eta}{2r^3}
\left[\frac{\ell c_a(4\zeta+3)}{\zeta}Z_2
+\ell c_b(3\zeta+4)Z_3\right] - \\ &
\frac{3+\eta}{2r^3}\ell^2
+\frac{\ell^2+1}{2r^2}
-\frac{1}{r},
\end{aligned}
\end{equation}
and, according to \eqref{eqG0}, the equations of motion are
\begin{equation}
\label{eqRed}
\begin{gathered}
\dot{p}_r = - \frac{\partial H}{\partial r}, \quad \dot{r} = \frac{\partial H}{\partial p_r}, \\
\dot{Z}_1=\frac{\Delta}{c_a}\frac{\partial H}{\partial Z_2} - \frac{\Delta}{c_b}\frac{\partial H}{\partial Z_3}, \quad
\dot{Z}_2=\frac{\Delta}{\ell}\frac{\partial H}{\partial Z_3}, \quad  \dot{Z}_3=-\frac{\Delta}{\ell}\frac{\partial H}{\partial Z_2}, \\
\dot{\Delta}=\left(\frac{Z_2Z_3-Z_1}{c_a}-\frac{Z_1Z_2-Z_3}{\ell}\right)\frac{\partial H}{\partial Z_2}
+\left(\frac{Z_2Z_3-Z_1}{c_b}-\frac{Z_1Z_3-Z_2}{\ell}\right)\frac{\partial H}{\partial Z_3}.
\end{gathered}
\end{equation}
The additional first integral can be written as
\begin{equation}
\label{Fred}
F(\boldsymbol{Z})=\frac{\ell c_a(4\zeta+3)}{\zeta}Z_2
+\ell c_b(3\zeta+4)Z_3.
\end{equation}
The variables in equations \eqref{eqRed} are separable.
Indeed, observe that the expression in square brackets in the Hamiltonian \eqref{eqHred} coincides exactly with the additional first integral \eqref{Fred}.
Consequently, on a fixed level set $F(\boldsymbol{Z})=f$, the subsystem governing the radial motion decouples:
\begin{equation}
\label{eq_pr}
\begin{gathered}
\frac{dr}{dt} = \frac{\partial H}{\partial p_r}, \quad
\frac{dp_r}{dt} = - \frac{\partial H}{\partial r}, \\
H=\frac{3\eta -1}{8} p_r^4 + \left( 1 - \frac{2\eta + 3}{r} + \frac{3\eta -1}{4r^2} \ell^2  \right)\frac{p_r^2}{2} + U_\text{eff}(r), \\
U_\text{eff}(r)=-\frac{1}{r} + \frac{\ell^2 + 1}{2 r^2} + \frac{f\eta - \ell^2(\eta+3)}{2r^3} +
\frac{3\eta - 1}{8r^4}\ell^4.
\end{gathered}
\end{equation}
Next, fixing the level set of the Casimir function at $N(\boldsymbol{Z})=\ell^{-1} \nu$ and taking into account that $F(\boldsymbol{Z})=f$, we obtain
\begin{equation}
\label{eq_Z23}
\begin{gathered}
Z_2=\frac{\zeta \beta(Z_1)}{3\ell(1 - \zeta^2)}, \quad Z_3=-\frac{\zeta \alpha(Z_1)}{3\ell(1 - \zeta^2)}, \\
\alpha(Z_1)=c_a (Z_1 - \nu)(4+3\zeta^{-1})+ c_b^{-1} f, \quad
\beta(Z_1) =c_b (Z_1-\nu)(3\zeta + 4) + c_a^{-1}f.
\end{gathered}
\end{equation}
Using these relations, we can write the equations of motion for the remaining variables in system \eqref{eqRed} in Hamiltonian form with one degree of freedom, with the function \eqref{eqC} serving as the Hamiltonian:
\begin{equation}
\label{eq_ZZ}
\begin{gathered}
kr^3\frac{d\Delta}{dt}=-\frac{\partial \widetilde{D}}{\partial Z_1}, \quad
kr^3\frac{dZ_1}{dt}=\frac{\partial  \widetilde{D}}{\partial \Delta}, \quad k=\frac{4\zeta}{3\ell \eta(1- \zeta^2)}={\rm const}, \\
 \widetilde{D}(\Delta, Z_1)=\frac{\Delta^2}{2} +V(Z_1)=\frac{1}{2}, \quad  V(Z_1)=\frac{Z_1^2}{2} + \zeta^2\frac{\alpha^2(Z_1) + 2\alpha(Z_1) \beta(Z_1) Z_1+ \beta^2}{18(\zeta^2-1)^2\ell^2}.
\end{gathered}
\end{equation}

Note that the introduction of reduced variables is unnecessary for deriving system \eqref{eq_pr}, which describes the radial motion. This system has previously been presented, for example, in \cite{GrossmanLevin2}. The advantage of the chosen variables is that they allow us to decouple subsystem \eqref{eq_ZZ}, which,
after the time reparameterization $d\tau = k r^3 dt$, can be analyzed independently of system \eqref{eq_pr}.
As a rule, the condition $kr^3>1$ holds, so that the new time variable $\tau$
increases more rapidly than the original time variable $t$.

We now consider how to recover the evolution of the original variables $\boldsymbol{z}$ from a known solution of equations \eqref{eq_pr} and \eqref{eq_ZZ}, that is, we consider the reconstruction procedure.
We introduce canonical spherical coordinates in which the position vector is given by
\begin{equation}
\label{eq_r}
\boldsymbol{r}=(r \sin \theta \cos \varphi, r \sin \theta \sin \varphi, r \cos\theta)
\end{equation}
and the components of the momentum are given by
\begin{equation}
\label{eq_p}
\begin{gathered}
p_1=\left( p_r \sin\theta +  \frac{ p_\theta \cos \theta}{r} \right) \cos \varphi - \frac{p_\varphi  \sin\varphi}{r \sin \theta}, \\
p_2=\left( p_r \sin\theta +  \frac{ p_\theta \cos \theta}{r} \right) \sin \varphi + \frac{p_\varphi  \cos\varphi}{r \sin \theta}, \quad
p_3=p_r \cos\theta -  \frac{ p_\theta \sin \theta}{r}.
\end{gathered}
\end{equation}
Assume that $\boldsymbol{M} \neq 0$, thus excluding the point $P_5$ from further consideration.
Then, using the freedom in choosing the orientation of the axes of the fixed
reference frame $OXYZ$, we align the $OZ$-axis with the vector $\boldsymbol{M}$.
This gives
\begin{equation}
\label{eqM123}
\begin{gathered}
M_1=S^a_1 + S^b_1 -p_\theta \sin\varphi  - p_\varphi \frac{\cos \varphi}{\tan  \theta} =0, \quad
M_2=S^a_2 + S^b_2 +p_\theta \cos\varphi  - p_\varphi \frac{\sin \varphi}{\tan  \theta} =0, \\
M_3=S^a_3 + S^b_3 + p_\varphi = \chi >0.
\end{gathered}
\end{equation}
Furthermore, using relation \eqref{eqC2}, we can express the component $M_3$ of the angular
momentum in terms of the previously introduced values of the other first integrals:
\begin{equation}
\label{eq_chi}
\chi=\sqrt{\ell^2 + c_a^2 + c_b^2 + 2 c_a c_b \nu}.
\end{equation}
We parameterize the angular momenta of the two bodies by the coordinates
$\boldsymbol{x}=(\pi_a, \pi_b, \Phi, \Psi)$ as follows:
\begin{equation}
\label{Sab}
\begin{gathered}
\boldsymbol{S}^a=\big[ \sqrt{c_a^2 - \pi_a^2}\sin(\Phi - \varphi),  \sqrt{c_a^2 - \pi_a^2}\cos(\Phi - \varphi), \pi_a   \big], \\
\boldsymbol{S}^b=\big[ \sqrt{c_b^2 - \pi_b^2}\sin(\Phi - \varphi - \Psi),  \sqrt{c_b^2 - \pi_b^2}\cos(\Phi - \varphi - \Psi), \pi_b   \big].
\end{gathered}
\end{equation}
From relations \eqref{eqM123}, we obtain
\begin{equation}
\label{p_theta}
\begin{gathered}
p_\theta=-\cos \Phi \sqrt{c_a^2 - \pi_a^2} - \cos(\Psi- \Phi)\sqrt{c_b^2 - \pi_b^2}, \quad p_\varphi=\chi-\pi_a - \pi_b,\\
  \theta =  \frac{\pi}{2} - \arctan\left( \frac{\sin(\Phi) \sqrt{c_a^2 - \pi_a^2} + \sin(\Phi - \Psi) \sqrt{c_b^2 - \pi_b^2}}{\chi - \pi_a - \pi_b}\right).
\end{gathered}
\end{equation}
Using \eqref{eq_chi} and \eqref{p_theta}, we obtain
\begin{equation}
\label{eq_pi_ab}
\pi_a=\frac{c_a}{\chi}\big( c_a + c_b Z_1 + \ell Z_2  \big), \quad \pi_b=\frac{c_b}{\chi}\big( c_b + c_a Z_1 + \ell Z_3  \big).
\end{equation}
The coordinates $\boldsymbol{x}$ are convenient in that, by virtue of \eqref{eq_pi_ab}, relation \eqref{eqC} can be written in the following form:
\begin{equation}
\label{eqD0}
D(\boldsymbol{Z}, \Delta) = \Delta^2 + \frac{\chi^2}{(\ell c_a c_b)^2}(c_a c_b Z_1 - \pi_a \pi_b)^2 -  \frac{\chi^2}{(\ell c_a c_b)^2}(c_a^2 - \pi_a^2)(c_b^2 - \pi_b^2 )=0.
\end{equation}
Dividing equation \eqref{eqD0} by its third term, we obtain a relation in which the sum of the squares of two expressions is equal to unity. This allows us to introduce the angle
variable $\Psi$ and express it in terms of $\boldsymbol{Z}$ and $\Delta$ as follows:
\begin{equation}
\label{sinPsi}
\sin \Psi = \frac{\ell c_a c_b \Delta}{\chi \sqrt{c_a^2 - \pi_a^2}  \sqrt{c_b^2 - \pi_b^2}}, \quad
\cos \Psi = \frac{c_a c_b Z_1 - \pi_a \pi_b}{ \sqrt{c_a^2 - \pi_a^2}  \sqrt{c_b^2 - \pi_b^2}}.
\end{equation}
Finally, from system \eqref{eqSystems} we obtain the equations governing the
evolution of the two remaining variables:
\begin{equation}
\label{eq_phiPsi}
\begin{aligned}
\frac{d\Phi}{dt}= {} &\frac{\Xi(r, p_r, \boldsymbol{x})}{\chi-\pi_a-\pi_b}  - \frac{\eta \pi_b(3\zeta+4)}{2 r^3} + \frac{\eta \pi_a(4\zeta+3)}{2\zeta r^3}\sqrt{\frac{c_b^2-\pi_b^2}{c_a^2-\pi_a^2}}\cos\Psi, \\
\frac{d\varphi}{dt}={} &\frac{\Xi(r, p_r, \boldsymbol{x})}{\chi-\pi_a-\pi_b}  - (\zeta^2-1)\frac{3\eta \pi_b}{2\zeta r^3} - (4\zeta+3) \frac{\eta\chi}{2\zeta r^3},
\end{aligned}
\end{equation}
$$
\begin{aligned}
\Xi={}&\frac{3}{2r^2}\left[ \frac{\eta}{\zeta r} - \left(\eta-\frac13\right)\left(p_r^2+\frac{\ell^2}{r^2}\right)-\frac23+\frac{2(\eta+1)}{r}\right]\\
&\times\left[\left(\sqrt{c_a^2-\pi_a^2}\sin\Phi+\sqrt{c_b^2-\pi_b^2}\sin(\Phi-\Psi)\right)^2+(\chi-\pi_a-\pi_b)^2\right]\\
&+\frac{3\eta(\zeta-\zeta^{-1})\sqrt{c_b^2-\pi_b^2}\sin(\Phi-\Psi)}{2r^3}\left(\sqrt{c_a^2-\pi_a^2}\sin\Phi+\sqrt{c_b^2-\pi_b^2}\sin(\Phi-\Psi)\right).
\end{aligned}
$$

Thus, once solutions of equations \eqref{eqRed} and \eqref{eq_ZZ} have been
obtained, the remaining variables can be reconstructed as follows. First, we fully determine the vector $\boldsymbol{Z}$ from relations \eqref{eq_Z23}. We then use relations \eqref{eq_pi_ab} to find $\pi_a$ and $\pi_b$, after which we determine $\Psi$ from \eqref{sinPsi}. Next, we obtain $\Phi$ and $\varphi$ by solving the differential equations \eqref{eq_phiPsi}. Finally, using relations \eqref{Sab}, \eqref{p_theta}, \eqref{eq_r}, and \eqref{eq_p}, we reconstruct all the variables of the original system \eqref{eqSystems}.
\begin{rem}
System \eqref{eqSystems} admits five functionally independent first integrals in involution. Hence, by the Liouville--Arnold theorem \cite{ArnoldKozlov}, each compact connected component of a common
level set of these integrals is a five-dimensional torus. Nevertheless, after reconstruction, the
integration of the system reduces to four quadratures determined by equations
\eqref{eq_pr}, \eqref{eq_ZZ}, and \eqref{eq_phiPsi}. Consequently, in the compact
case, the trajectories lie on four-dimensional tori. The reduction in the
dimension of the invariant tori is due to the existence of the additional
noncommuting integrals of motion $M_1$ and $M_2$, which were taken into account
when choosing the orientation of the fixed reference frame $OXYZ$.
\end{rem}
The reconstruction procedure described above does not cover all possible values
of the variables $\boldsymbol{x}$ and $p_\varphi$.
We single out the following cases and consider each separately:
\begin{itemize}
\item[(i)] $\pi_a=\pm c_a$ and $\pi_b=\pm c_b$;
\item[(ii)] $\pi_a=\pm c_a$ or $\pi_b=\pm c_b$;
\item[(iii)] $p_\varphi=\chi - \pi_a - \pi_b=0$.
\end{itemize}
The first case corresponds to collinear configurations.
For definiteness, set $\pi_a=c_a$ and $\pi_b=c_b$. Then, from \eqref{eqD0} we
obtain
$$
\Delta=0, \quad Z_1=1.
$$
In this case, it follows from \eqref{eq_pi_ab} and \eqref{eq_chi} that
$Z_3=Z_2=1$, which corresponds to the point $P_1$. At this point, according to
\eqref{p_theta}, we have $p_\theta=0$ and $\theta=\dfrac{\pi}{2}$, so that the
trajectory lies entirely in the equatorial plane. The equation governing the
evolution of the angle $\varphi$ takes the form
$$
\frac{d\varphi}{dt}=\frac{3(\chi - c_a - c_b)}{2r^2}\left[ \frac{\eta}{\zeta r} - \left(\eta-\frac13\right)\left(p_r^2+\frac{\ell^2}{r^2}\right)-\frac23+\frac{2(\eta+1)}{r}\right]  - (\zeta^2-1)\frac{3\eta c_b}{2\zeta r^3} - (4\zeta+3) \frac{\eta\chi}{2\zeta r^3}.
$$
Thus, the points $P_1,\ldots,P_4$ correspond to planar trajectories of system \eqref{eqSystems}.

Unlike condition (i), the other two conditions do not define invariant manifolds
of system \eqref{eqSystems}.
Therefore, each of these two conditions may be satisfied at some later instant
even if it was not satisfied initially.

In case (ii), relations \eqref{sinPsi} defining the angle $\Psi$ have a singularity.
Nevertheless, upon substitution of \eqref{sinPsi}, the right-hand sides of
equations \eqref{eq_phiPsi} are well defined even at these points. This allows
the reconstruction procedure described above to be applied in this case as well,
with appropriate modifications.

In case (iii), we have $p_\varphi=0$, so that the angle $\theta$ can no longer be
determined from the first two equations in \eqref{eqM123}, and the reconstruction
procedure described above is no longer applicable. By suitably choosing the
values of the first integrals in \eqref{eq_ZZ}, we can restrict the variable
$Z_1$ to a range in which case (iii) is necessarily excluded. In what follows,
we assume throughout the reconstruction that $Z_1$ takes values only within this
range.

\section{Critical Solutions}
\label{sectionOrbit}
One of the principal approaches to analyzing the trajectories of an integrable
system (see, e.g., \cite{Smale,BolsinovBorisovMamaev}) is based on identifying
critical solutions corresponding to bifurcations of the common level sets of the
first integrals. In the case under consideration, such solutions are determined
by the fixed points of either system \eqref{eq_pr} or system \eqref{eq_ZZ}.
Their analysis allows us to trace changes in the structure of the phase portrait
as the values of the first integrals vary and to classify the possible types of
motion of the system.

We first consider the Hamiltonian system \eqref{eq_pr} with one degree of freedom, which describes the evolution of $r$ and $p_r$.
This system depends only on the values $\ell$ and $f$ of two first integrals and the fixed value $h=H(p_r,r)$ of the Hamiltonian.
The equilibria of this system correspond to spherical orbits along which the distance between the bodies remains constant.

For equilibria with $p_r=0$, the value of the radial coordinate $r=r_c={\rm const}$
is determined by the condition
$$
\left. \frac{d U_\text{eff}}{dr} \right|_{r=r_c}=0.
$$
Solving this equation for $f$ and substituting the resulting expression into the
Hamiltonian $H(p_r,r)$, we obtain
$$
\begin{gathered}
f_0(r_c)=\frac{r_c(r_c-1-\ell^2)}{3\eta}
+\frac{(3+\eta)\ell^2}{2\eta}
+\frac{(1-3\eta)\ell^4}{6\eta r_c}, \\
h_0(r_c)=
\frac{1+\ell^2-4r_c}{6r_c^2}
+\frac{(1-3\eta)\ell^4}{24r_c^4}.
\end{gathered}
$$
For fixed $\ell={\rm const}$, these relations define the following curve
on the plane of first integrals $\mathbb{R}^2_{f, h}$:
$$
\Sigma^{(r)}_0=\{ (f, h) \ |  \ f=f_0(r_c), \ h=h_0(r_c) \} \subset \mathbb{R}^2_{f, h}.
$$
We now investigate the stability of these equilibria. The linearization matrix
at these equilibria takes the form
$$
{\bf A}_0=\left.\begin{pmatrix}
-\dfrac{\partial^2 H}{\partial p \partial r} & \dfrac{\partial^2 H}{\partial r^2} \\[10pt]
\dfrac{\partial^2 H}{\partial p^2} & \dfrac{\partial^2 H}{\partial p \partial r}
\end{pmatrix}\right|_{\substack{p_r=0, \\ r=r_c}}=\begin{pmatrix}
0 & \left. \dfrac{ d^2 U_\text{eff}}{dr^2} \right|_{r=r_c} \\[10pt]
\left.\dfrac{\partial^2 H}{\partial p^2} \right|_{\substack{p_r=0, \\ r=r_c}} & 0
\end{pmatrix},
$$
where the explicit form of the Hamiltonian in \eqref{eq_pr} has been taken into
account. Consequently, the characteristic polynomial can be written as
$$
P(\lambda)=\lambda^2 + \det {\bf A}_0, \quad \det {\bf A}_0=-\left. \dfrac{ d^2 U_\text{eff}}{dr^2} \right|_{r=r_c}\cdot \left.\dfrac{\partial^2 H}{\partial p^2} \right|_{\substack{p_r=0, \\ r=r_c}}.
$$
It follows that, for $\det {\bf A}_0>0$, the fixed point of system \eqref{eq_pr}
is a stable center, whereas for $\det {\bf A}_0<0$, it is an unstable saddle.

Since system \eqref{eq_pr} is not a natural Hamiltonian system, a change in the
stability of its equilibria can occur both at points where the second derivative
of the effective potential vanishes,
\begin{equation}
\label{eqdU}
\left. \dfrac{ d^2 U_\text{eff}}{dr^2} \right|_{r=r_c}=\frac{2}{r_c^3} - \frac{1 + \ell^2}{r_c^4} + \frac{(3\eta - 1)\ell^4}{2 r_c^6}=0,
\end{equation}
and at points satisfying the condition
\begin{equation}
\label{eqdH}
\left.\dfrac{\partial^2 H}{\partial p^2}
\right|_{\substack{p_r=0, \\ r=r_c}}=1 + \frac{(3\eta - 1)\ell^2}{2 r_c^2} - \frac{3 + 2\eta}{r_c}=0.
\end{equation}
Thus, the stability analysis of equilibria incorporating post-Newtonian corrections carried out in \cite{GrossmanLevin2} is incomplete. It relies exclusively on an analysis of the critical points of the effective potential and therefore fails to take into account all possible mechanisms of stability change.

\begin{figure}[!ht]
		\begin{center}
			\includegraphics[scale=0.8]{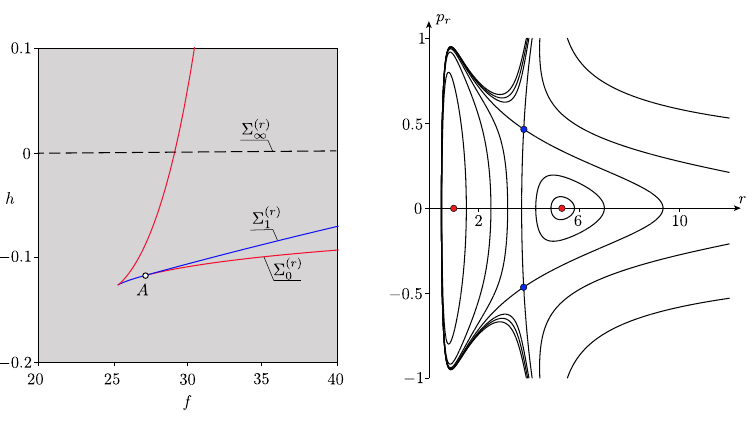}
		\end{center}
		\caption{Bifurcation diagram for fixed $\zeta=\dfrac{1}{3}$ and $\ell=2$, and the phase portrait for $f=38$. Stable spherical orbits are shown in red and unstable spherical orbits in blue.}
		\label{fig01}
	\end{figure}

\begin{figure}[!ht]
		\begin{center}
			\includegraphics[scale=0.8]{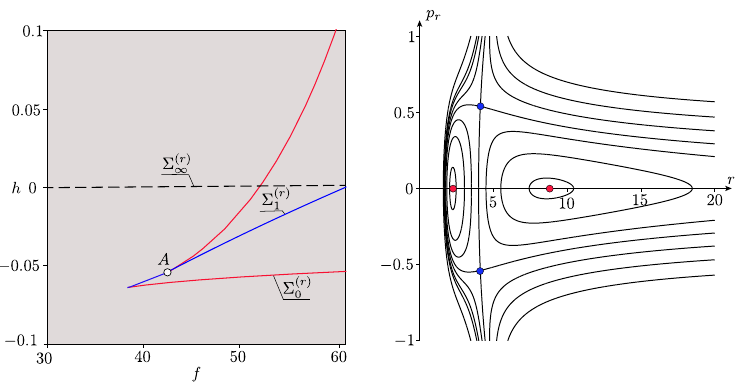}
		\end{center}
		\caption{Bifurcation diagram for fixed $\zeta=\dfrac{1}{3}$ and $\ell=3$, and the phase portrait for $f=60$. Stable spherical orbits are shown in red and unstable spherical orbits in blue.}
		\label{fig02}
	\end{figure}

Condition \eqref{eqdU} corresponds to a cusp on the curve $\Sigma^{(r)}_0$. We denote the corresponding value of the radial coordinate by $r_*$. In turn, the change in stability that occurs when condition \eqref{eqdH} is satisfied is accompanied by the emergence of new equilibria of system \eqref{eq_pr} for which $p_r\neq 0$. These equilibria are given by
\begin{equation}
\begin{gathered}
\label{Sigma1r}
r=
\frac{4\eta^2+9\eta+10+
\sqrt{Q}}
{2(4-\eta)}, \quad
p_r=\pm\sqrt{
\frac{8(4-\eta)\big(2(\eta-1)\ell^2+3\eta f\bigr)}
{(4\eta^2+9\eta+10+\sqrt Q)^2}
-\frac{8(\eta+1)}{4\eta^2+9\eta+10+\sqrt Q}}, \\
Q=(4\eta^2+9\eta+10)^2
+6\eta(3\eta-1)(\eta-4)(\ell^2+2f).
\end{gathered}
\end{equation}
Substituting these expressions into the Hamiltonian $H(p_r,r)$, we obtain
$$
h_1(f)=\frac{1}{6(1-3\eta)}
\left(
3-\frac{4(4-\eta)^2
(4\eta^2+9\eta+10+2\sqrt Q)}
{(4\eta^2+9\eta+10+\sqrt Q)^2}
\right).
$$
Then, fixing $\ell={\rm const}$, we obtain the following curve:
$$
\begin{gathered}
\Sigma^{(r)}_1=\{ (f, h) \ |  \ h=h_1(f), f\in(f_A, +\infty) \} \subset \mathbb{R}^2_{f, h}, \\
f_A=\frac{\eta+1}{3\eta}
\left(2\eta+3+\sqrt{(2\eta+3)^2+2\ell^2(1-3\eta)}\right)
+\frac{2\ell^2(1-\eta)}{3\eta}.
\end{gathered}
$$
For the value $f=f_A$ of the first integral, relations \eqref{Sigma1r} yield $p_r=0$, which corresponds to condition \eqref{eqdH} being satisfied on the curve $\Sigma^{(r)}_0$. We denote this point on the curve $\Sigma^{(r)}_0$ by $A$ and the corresponding value of the radial coordinate by $r_A$. The equilibria corresponding to $\Sigma^{(r)}_1$ are unstable saddles (see Figs.~\ref{fig01} and~\ref{fig02}). The explicit expression for the characteristic polynomial is omitted here because it is cumbersome.

The curves $\Sigma^{(r)}_0$ and $\Sigma^{(r)}_1$ obtained above describe local
bifurcations. The system under consideration also exhibits a nonlocal bifurcation
associated with a change in the structure of the function $H(p_r,r)$ as
$r\to +\infty$:
$$
h_{\infty}=\lim_{r\to+\infty} H( p_r, r) = \frac{p_r^2}{2} -\frac{1 - 3\eta}{8}p_r^4.
$$
For $p_r\in(-1,1)$, it follows from \eqref{eqZetta} that $h_{\infty}\geqslant 0$. Hence, the straight line defining the nonlocal bifurcation is given by
$$
\Sigma_\infty^{(r)}=\{ (f,h) \ | \ h=0\}  \subset \mathbb{R}^2_{f, h}.
$$

\begin{rem}
Additional equilibria can be obtained by making the substitution $\sqrt{Q}\to -\sqrt{Q}$ in relations \eqref{Sigma1r}. However, these equilibria occur at sufficiently small values of distance $r$ and are therefore excluded from consideration.
\end{rem}

Two distinct cases arise depending on the relative positions of the curves $\Sigma^{(r)}_0$ and $\Sigma^{(r)}_1$: $r_A>r_*$ (see Fig.~\ref{fig01})
and $r_A<r_*$ (see Fig.~\ref{fig02}). In the first case, the radial coordinate of the stable circular orbits $\Sigma^{(r)}_1$ takes values in the range
$$
r_c\in(0, r_*)\cup(r_A, +\infty),
$$
whereas in the second case, we have
$$
r_c\in(0, r_A)\cup(r_*, +\infty).
$$
Thus, in contrast to geodesics in the Kerr metric \cite{BizyaevMamaevD, CompereLiuLong}, the stability of the equilibria $\Sigma_0^{(r)}$ can change not only at the point $r=r_*$, which
corresponds to the cusp in the plane of first integrals. In the system under consideration, a change in stability is also associated with the emergence of new equilibria $\Sigma_1^{(r)}$. A similar mechanism of stability change for spherical orbits was previously identified in \cite{BizyaevSchwarzschild} for a spinning body whose motion in Schwarzschild spacetime is governed by the Mathisson\,--\,Papapetrou\,--\,Dixon equations.

We next consider the natural Hamiltonian system \eqref{eq_ZZ}. It describes the evolution of $(Z_1, \Delta)$ and depends parametrically on the five values $\ell, f, c_a, c_b, \nu$ of the first integrals of the original system \eqref{eqSystems}, while its Hamiltonian $\widetilde{D}(\Delta, Z_1)$ takes the fixed value $0.5$.

In what follows, we fix the magnitudes $c_a$ and $c_b$ of the angular momenta of the two bodies, as well as the value of $\nu$, and investigate the trajectories of system \eqref{eq_ZZ} as functions of $\ell$ and $f$, which define the plane $\mathbb{R}^2_{\ell, f}$. The collinear configurations are fixed points of system \eqref{eq_ZZ} and are represented in the plane $\mathbb{R}^2_{\ell, f}$ by points with the following coordinates:
$$
\begin{aligned}
 P_{1, 2}: \quad f&=  c_a c_b ( \nu - 1)\left( 4 + 3 \frac{\zeta c_b + \zeta^{-1}c_a}{c_a + c_b} \right), \quad \ell =\pm \frac{ c_a c_b (\nu - 1)}{c_a + c_b} \\
 P_{3, 4}: \quad f&=  c_a c_b ( \nu + 1)\left( 4 - 3 \frac{\zeta c_b - \zeta^{-1}c_a}{c_a - c_b} \right), \quad \ell ={\pm } \frac{ c_a c_b (\nu + 1)}{c_a - c_b},
 \end{aligned}
$$
where the upper sign in the expression for $\ell$ corresponds to the points $P_1$ and $P_3$, and the lower sign to the points $P_2$ and $P_4$. The equilibria of system \eqref{eq_ZZ} for which the angular momenta of the two bodies are aligned, $\boldsymbol{S}^a\uparrow\uparrow\boldsymbol{S}^b$, are always stable, since
$$
P_{1, 2}: \ \frac{d^2 V}{dZ_1^2} = \left[1 +\frac{ c_a + c_b}{3(1 - \nu)(\zeta^2 - 1)}\left(\frac{ 4\zeta + 3}{c_b} - \zeta\frac{3 \zeta + 4}{c_a}\right)\right]^2 + \frac{4 \zeta (c_a + c_b)^2 (4 \zeta + 3) (3 \zeta + 4)}{9 c_a c_b(1 - \nu)^2(1-\zeta^2)^2}>0.
$$
For the equilibria in which the angular momenta are antialigned, $\boldsymbol{S}^a\uparrow\downarrow\boldsymbol{S}^b$, we obtain
$$
P_{3, 4}: \ \frac{d^2 V}{dZ_1^2} = \left[1 -\frac{ c_a - c_b}{3(1 + \nu)(\zeta^2 - 1)}\left(\frac{ 4\zeta + 3}{c_b} + \zeta\frac{3 \zeta + 4}{c_a}\right)\right]^2 - \frac{4 \zeta (c_a + c_b)^2 (4 \zeta + 3) (3 \zeta + 4)}{9 c_a c_b(1 + \nu)^2(1-\zeta^2)^2}.
$$
Consequently, the equilibria $P_3$ and $P_4$ are both stable if $\dfrac{d^2 V}{dZ_1^2} >0$ and both unstable if $\dfrac{d^2 V}{dZ_1^2} <0$.

For the equilibria of system \eqref{eq_ZZ} corresponding to noncollinear configurations, we have $\Delta=0$ and $Z_1=z_c={\rm const}$. Hence, these equilibria are determined by the following relations:
$$
\left. \frac{d V}{dZ_1} \right|_{Z_1=z_c}=0, \quad V(z_c)=\frac{1}{2}.
$$
Solving these relations for $\ell$ and $f$, we obtain the first curve:
$$
\begin{gathered}
\Sigma^{(Z)}_0=\{ \Sigma^{(Z)}_{0+}\cup \Sigma^{(Z)}_{0-}\} \subset \mathbb{R}^2_{\ell, f}, \\
\Sigma^{(Z)}_{0\pm}= \big\{ (\ell, f) \ | \ \ell=\ell_\pm(z_c), f=f_\pm(z_c), \ z_c \in(-1,1) \big\},
\end{gathered}
$$
where the upper sign corresponds to $\Sigma^{(Z)}_{0+}$ and the lower sign to $\Sigma^{(Z)}_{0-}$.
The other curve is defined as follows:
$$
\begin{gathered}
\Sigma^{(Z)}_1=\{\Sigma^{(Z)}_{1+}\cup \Sigma^{(Z)}_{1-} \} \subset \mathbb{R}^2_{\ell, f}, \\
\Sigma^{(Z)}_{1\pm}=\big\{ (\ell, f) \ | \ \ell=-\ell_\pm(z_c), f=f_\pm(z_c), \ z_c \in(-1,1) \big\},
\end{gathered}
$$
where the upper sign corresponds to $\Sigma^{(Z)}_{1+}$ and the lower sign to $\Sigma^{(Z)}_{1-}$.
The following functions have been introduced in the definitions of both curves:
$$
\begin{aligned}
f_\pm=
&\frac{c_a c_b}{(c_bz_c+c_a)(c_az_c+c_b)}
\Bigg[
(\nu-z_c)\big(\alpha_0(c_az_c+c_b)
+\beta_0(c_bz_c+c_a)\big) - \\
&\frac{1-z_c^2}{2}\Big(\alpha_0(c_b\nu+c_a)+\beta_0(c_a\nu+c_b) \pm
\sqrt{(\alpha_0(c_b\nu+c_a)-\beta_0(c_a\nu+c_b))^2
+4\alpha_0\beta_0(c_bz_c+c_a)(c_az_c+c_b)}
\Big)
\Bigg].\end{aligned}
$$
$$
\begin{gathered}
\ell_\pm=\frac{1}{3\sqrt{2}(\zeta- \zeta^{-1})}\sqrt{
 \frac{( (\nu- z_c)(\alpha_0+\beta_0)-f_\pm(c_a^{-1}+c_b^{-1}))^2}{1-z_c}
 +\frac{((\nu-z_c)(\alpha_0-\beta_0)+f_\pm(c_a^{-1}-c_b^{-1}))^2}{1+z_c}}, \\
 \alpha_0=c_a(4 + 3\zeta^{-1}), \quad \beta_0=c_b(4 + 3\zeta).
 \end{gathered}
$$

\begin{figure}[!ht]
		\begin{center}
			\includegraphics[scale=0.9]{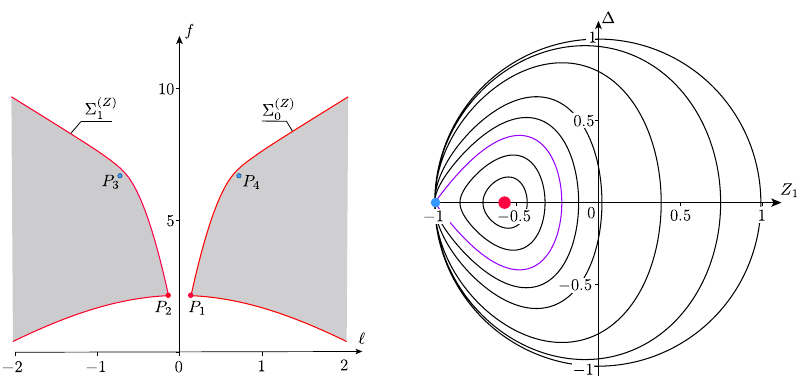}
		\end{center}
		\caption{Bifurcation diagram for fixed $\zeta=\dfrac{1}{3}$, $c_a=0.25$, $c_b=2.5$, and $\nu=1.6$, and the phase portrait for $f\approx 6.68055$ and various values of $\ell>0$. Stable orbits are shown in red and unstable orbits in blue. The separatrix associated with the unstable fixed point $P_4$ is shown in purple.}
		\label{fig03}
	\end{figure}

\begin{figure}[!ht]
		\begin{center}
			\includegraphics[scale=0.9]{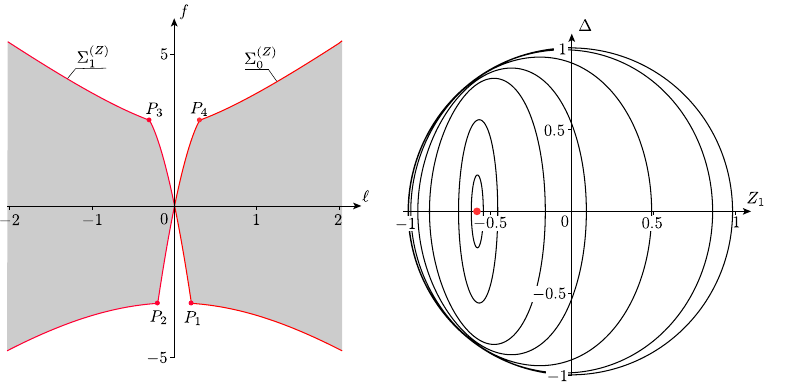}
		\end{center}
		\caption{Bifurcation diagram for fixed $\zeta=\dfrac{1}{3}$, $c_a=0.25$, $c_b=2.5$, and $\nu=0.1$, and the phase portrait for $f=2$ and various values of $\ell>0$. Stable orbits are shown in red.}
		\label{fig04}
	\end{figure}

The curves $\Sigma^{(Z)}_0$ and $\Sigma^{(Z)}_1$ in the plane $\mathbb{R}^2_{\ell, f}$, together with the points corresponding to the collinear configurations, are shown in Figs.~\ref{fig03} and~\ref{fig04}. Figure~\ref{fig03} illustrates a representative example of these curves for the case in which the collinear configurations $P_3$ and $P_4$ are unstable, whereas Fig.~\ref{fig04} illustrates the case in which both configurations are stable. In addition, the region of possible motion (RPM), shaded in gray in these figures, is defined by the inequality
$$
\Delta^2 = 1 - 2 V(Z_1) \geqslant 0.
$$
As can be seen, the curves $\Sigma^{(Z)}_0$ and $\Sigma^{(Z)}_1$ lie on the boundary of the RPM. Consequently, the corresponding equilibria of system \eqref{eq_ZZ} are stable (see \cite{BolsinovBorisovMamaev} for details). This result can also be obtained by evaluating the second derivative of the potential $V(Z_1)$ at these equilibria.

Figures~\ref{fig03} and~\ref{fig04} also show phase portraits for a fixed value of $f$ and various values of $\ell$. The value of $f$ for the phase portrait in Fig.~\ref{fig03} was chosen so that the portrait
includes the unstable point corresponding to the collinear configuration $P_4$.
As can be seen from these phase portraits, the admissible range of the variable $Z_1$
expands as the orbital angular momentum $\ell$ increases.
In the limit $\ell \to +\infty$, the phase trajectory tends to a circle since
$$
\lim_{\ell \to +\infty} \widetilde{D}(\Delta, Z_1)=\frac{\Delta^2 + Z_1^2}{2}=\frac{1}{2}.
$$

\begin{figure}[!ht]
\begin{center}
\includegraphics[scale=0.7]{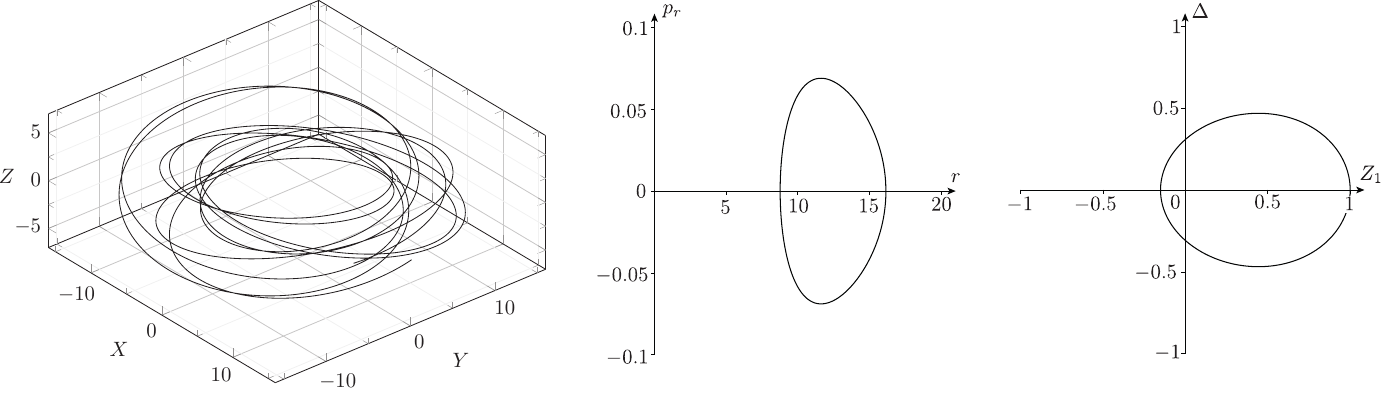}
\end{center}
\caption{Trajectory traced by the vector $\boldsymbol{r}$ in the fixed reference frame $OXYZ$ for the fixed parameter values
$\zeta=\dfrac{1}{3}$, $c_a=0.25$, $c_b=2.5$, $\nu=15$, $h=-0.033$, $\ell=4.12$, and $f=5$. The trajectory shown corresponds to the initial conditions $r(0)\approx 16.156$, $p_r(0)=0$, $Z_1(0)\approx 0.9997$, $\Delta(0)=0$, $\Phi(0)=0$, and $\varphi(0)=0$. The projections of this trajectory onto the $(r, p_r)$ and $(Z_1, \Delta)$ planes are also shown.}
\label{curve3d}
\end{figure}

Note that not all trajectories of system \eqref{eq_ZZ} are of physical interest, since their
physical realizability within the approximation under consideration depends strongly on the
evolution of the radial coordinate $r(t)$. In particular, a trajectory may enter, in finite
time, a region of small values of $r$ where the post-Newtonian approximation is no longer
applicable. The investigation of such regimes is beyond the scope of this study.
Nevertheless, Fig.~\ref{curve3d} shows an example of a trajectory along which the condition
$r>9$ holds. To construct this trajectory in the fixed reference frame $OXYZ$, we applied the
reconstruction procedure described above to the components of the vector $\boldsymbol{r}$.
Figure~\ref{curve3d} clearly shows that, when the spin--orbit interaction is taken into
account, the trajectories of the bodies no longer lie in a fixed plane.

\clearpage
\section{Conclusion}
\label{diss}

To conclude, we discuss how the inclusion of corrections of order higher than 1.5PN affects the reduction carried out earlier.
For the variables $\boldsymbol{y}$ to allow the original system to be reduced to a system with two degrees of freedom, the following two conditions must be satisfied:
\begin{itemize}
\item[---] the equations of motion admit the Poisson bracket \eqref{eqSSS};
\item[---] the system admits three integrals of motion $\boldsymbol{L}^2$, $\boldsymbol{M}^2$, and $M_3$.
\end{itemize}
It turns out that these conditions may also be satisfied when other corrections are included.

Explicit expressions for all PN corrections in ADM coordinates can be found in the review \cite{Schafer2024}. The review \cite{Schafer2024} also provides references to the original papers in which these corrections were first derived.
However, not all of the corrections are presented in the center-of-mass frame. Therefore, we will also provide references to explicit expressions for these corrections in the center-of-mass frame in terms of the dimensionless variables \eqref{bvar}.

Post-Newtonian corrections are used in modeling gravitational waves emitted by two colliding black holes
(see, e.g., \cite{Hannam2008, Campanelli2009}). Such studies often restrict the analysis to corrections through 3.5PN order, presumably because nonlocal terms arise at 4PN order \cite{Schafer2024}, while the dynamics becomes dependent on the internal structure of the bodies at 5PN order \cite{Kopeikin}. Note that even at distances
$r<12$ between the bodies, the evolution of the radial coordinate \cite{Campanelli2009}
obtained by numerically solving the equations of motion in the 3.5PN approximation can be
brought into qualitative agreement with the results of numerical relativity (NR) simulations.
\begin{table}[!hp]
    \centering
    \caption{Post-Newtonian corrections. A dash (---) denotes an absent term, and an asterisk
    ($\star$) indicates a nonzero contribution to the force $\boldsymbol{F}_\text{rad}$.
    The red line separates the terms of 1.5PN order considered in this study
    from the higher-order terms.}
    \label{tab:diag}
    \begin{tabular}{|p{3cm}|p{3cm}|p{3.8cm}|p{3cm}|p{3cm}|}
        \hline
        $n$PN order \newline $(1/c)^{2n}$ & Orbital Hamiltonian & Spin--orbit Hamiltonian & Spin--spin Hamiltonian & Dissipative force $\boldsymbol{F}_\text{rad}$ \\
        \hline
        0   & $\widehat{H}_N$     & --- & --- & --- \\
        1   & $\widehat{H}_{1PN}$ & --- & --- & --- \\
        1.5 & --- & $\widehat{H}_{SO}^{LO}$ & --- & --- \\ \arrayrulecolor{red}\hline \arrayrulecolor{black}
        2   & $\widehat{H}_{2PN}$ & --- & $\widehat{H}_{SS}^{LO}$ & --- \\
        2.5 & --- & $\widehat{H}_{SO}^{NLO}$ & --- & $\star$ \\
        3   & $\widehat{H}_{3PN}$ & --- & $\widehat{H}_{SS}^{NLO}$ & --- \\
        3.5 & --- & $\widehat{H}_{SO}^{NNLO}$ & --- & $\star$ \\
        \hline
    \end{tabular}
\end{table}

Using the dimensionless variables \eqref{bvar}, we write the Hamiltonian in the center-of-mass frame through 3.5PN order in the following form:
\begin{equation}
\label{eqHHH}
H(\boldsymbol{r}, \boldsymbol{p}, \boldsymbol{S}^{a}, \boldsymbol{S}^{b}) = H_{O}(\boldsymbol{r}, \boldsymbol{p}) + H_{SO}(\boldsymbol{r}, \boldsymbol{p}, \boldsymbol{S}^{a}, \boldsymbol{S}^{b}) + H_{SS}(\boldsymbol{r}, \boldsymbol{p}, \boldsymbol{S}^{a}, \boldsymbol{S}^{b}),
\end{equation}
where the orbital Hamiltonian $H_{O}$ comprises the Newtonian term and the post-Newtonian corrections \cite{GrossmanLevin1}:
$$
H_O = H_\text{Newt} + H_{1PN} + H_{2PN} + H_{3PN}.
$$
We write the spin--orbit Hamiltonian $H_{SO}$ in the following form \cite{Nagar2011}:
$$
H_{SO} = H_{SO}^{LO} + H_{SO}^{NLO} + H_{SO}^{NNLO},
$$
where $H_{SO}^{LO}$ is the leading-order term in the expansion, and $H_{SO}^{NLO}$ and $H_{SO}^{NLO}$ are the next two terms in the expansion.

The Hamiltonian describing the spin--spin interaction is given by
$$
H_{SS} = H_{SS}^{LO} + H_{SO}^{NLO},
$$
where $H_{SS}^{LO}$ is the leading-order term in the expansion, and $H_{SS}^{NLO}$ is the next-to-leading-order term.

The equations of motion through 3.5PN order can be written as
\begin{equation}
\label{eqqq}
\begin{gathered}
\frac{d\boldsymbol{r}}{dt}=\frac{\partial H}{\partial \boldsymbol{p}}, \quad
\frac{d\boldsymbol{p}}{dt}=-\frac{\partial H}{\partial \boldsymbol{r}} + \boldsymbol{F}_\text{rad}, \\
\frac{d\boldsymbol{S}^a}{dt}=\frac{\partial H}{\partial \boldsymbol{\boldsymbol{S}^a}} \times \boldsymbol{S}^a, \quad
\frac{d\boldsymbol{S}^b}{dt}=\frac{\partial H}{\partial \boldsymbol{\boldsymbol{S}^b}} \times \boldsymbol{S}^b,
\end{gathered}
\end{equation}
where $\boldsymbol{F}_\text{rad}$ is the force due to the emission of gravitational waves
\cite{Astrophysicalbinary}.

Upon transformation to the dimensional variables using \eqref{bvar}, the Hamiltonian
\eqref{eqHHH} takes the following form:
$$
\widehat{H}=H\mu c^2.
$$
The post-Newtonian corrections to the Hamiltonian $\widehat{H}$, grouped according to inverse powers of the speed of light, are summarized in Table~\ref{tab:diag}. Here, the angular momenta $\boldsymbol{S}^a$
and $\boldsymbol{S}^b$ of the bodies are assumed to be of order $c^{-1}$ \cite{Schafer2024}.
Table~\ref{tab:diag2} lists the known additional integrals of motion at 1.5PN and 2PN orders.

\begin{table}[!hp]
    \centering
    \caption{Integrals of motion in involution}
    \label{tab:diag2}
    \begin{tabular}{|p{2.0cm}|p{2.5cm}|p{2.5cm}|p{2.5cm}|p{4cm}|}
        \hline
        $n$PN order \newline $(1/c)^{2n}$ & Number of degrees of freedom
        & Number of integrals in involution
        & Integrals in involution
        & Additional integrals in involution for equal masses $\zeta=1$ \\
        \hline
        1.5 & 5 & 5 & $H$, $\boldsymbol{L}^2$, $\boldsymbol{M}^2$, $M_3$, $F$ & $(\boldsymbol{S}^a, \boldsymbol{S}^b)$ \\ \hline
        2   & 5 & 3 & $H$, $\boldsymbol{M}^2$, $M_3$ & $(\boldsymbol{S}^a, \boldsymbol{S}^b)$, $7\boldsymbol{L}^2 + 4 F$ \\ \hline
    \end{tabular}
\end{table}

At 2PN order, the orbital angular momentum $\boldsymbol{L}^2$  is no longer conserved 
due to the inclusion of the spin--spin interaction described by the Hamiltonian $H_{SS}$.
Following \cite{Nagar2011}, we neglect this interaction and the force $\boldsymbol{F}_\text{rad}$ 
while retaining all the other corrections listed in Table~\ref{tab:diag}. In this case, 
system \eqref{eqqq} admits the Poisson bracket \eqref{eqSSS} and the additional integrals of 
motion $\boldsymbol{L}^2$, $\boldsymbol{M}^2$, and $M_3$.
Thus, the variables \eqref{eqZ123Delta} still allow the original system to be reduced to a 
system with two degrees of freedom of the form \eqref{eqRed}, albeit with a different 
Hamiltonian.
This reduced system does not admit the additional integral $F$ and is generally likely to 
exhibit chaotic trajectories. This is suggested by the results of \cite{Mei2013}, in which 
trajectories with a positive maximal Lyapunov exponent were found for the original system 
\eqref{eqqq}. The advantage of the reduction is that the problem reduces to the analysis of a 
two-dimensional Poincar\'{e} map. The study of this map is an interesting problem in its own right.

Let us further simplify the Hamiltonian \eqref{eqHHH} (see, e.g., \cite{GrossmanLevin1}, \cite{GrossmanLevin2}) by retaining corrections through 3PN order in the orbital Hamiltonian and only the leading-order term $H_{SO}^{LO}$ in the spin--orbit Hamiltonian. In this case, the variables \eqref{eqRed} also allow a reduction to a system with two degrees of freedom of the form \eqref{eqRed}. Explicit calculations show that the resulting system retains the additional integral $F$ and still admits separation of variables. Moreover, the evolution of the variables $Z_1$ and $\Delta$ is governed by the same system \eqref{eq_ZZ}. Consequently, the results of the qualitative analysis of system \eqref{eq_ZZ} obtained in Section~\ref{sectionOrbit} remain valid.

The qualitative analysis of trajectories in the 2PN approximation with the spin--spin interaction included for two bodies of equal mass remains an open problem, since, according to Table~\ref{tab:diag2}, this system is integrable by the Liouville--Arnold theorem.
Another interesting problem is to investigate the effects of higher-order post-Newtonian corrections on the critical orbits described in Section~\ref{sectionOrbit}.
These orbits correspond to structurally stable periodic solutions of the reduced system and therefore persist under sufficiently small perturbations (see, e.g., \cite{Treshchev}), but may undergo bifurcations as the parameters vary.

\begin{acknowledgments}
The author extends appreciation to I.S. Mamaev for discussing the topics covered
in this paper. 
\end{acknowledgments}

\renewcommand{\bibsection}{\section*{References}}
\bibliography{bibliography}

\end{document}